\documentclass[conference]{IEEEtran}
\IEEEoverridecommandlockouts
\usepackage{amsmath,amsthm,amscd,amsfonts,amssymb,enumitem}
\usepackage{latexsym}
\usepackage{multirow,ltablex}
\usepackage{graphicx,epstopdf,wrapfig}
\usepackage{soul,color}
\usepackage{bm,bbm}
\usepackage{algorithmic}
\usepackage{algorithm}
\usepackage{array}
\usepackage{textcomp}
\usepackage{stfloats}
\usepackage{url}
\usepackage{verbatim}

\usepackage{cite}

\newtheorem{thm}{Theorem}[section]

\def\RR{\mathbb R}
\def\EE{\mathbb E}
\def\PP{\mathbb P}
\def\ONE{\mathbbm 1}

\def\oo{\mathcal O}

\def\kk{\mathcal K}
\def\ll{\mathcal L}
\def\pp{\mathcal P}
\def\ss{\mathcal S}
\def\ww{\mathcal W}

\makeatletter
\def\@IEEEaftertitletext{\vspace{-1cm}}
\makeatother

\def\BibTeX{{\rm B\kern-.05em{\sc i\kern-.025em b}\kern-.08em
    T\kern-.1667em\lower.7ex\hbox{E}\kern-.125emX}}

\begin{document}

	\title{
		Random multi-layer sampling on simplicial complexes\thanks{This project is funded by the Deutsche Forschungsgemeinschaft (DFG, German Research Foundation) - Project number 442047500 through the Collaborative Research Center ``Sparsity and Singular Structures” (SFB 1481) and the European Union (ERC, HIGH-HOPeS, 101039827).}
	}

	\author{
		\IEEEauthorblockN{1\textsuperscript{st} Dhiraj Patel}
		\IEEEauthorblockA{\textit{Depts of Computer Science and Biology,}\\
		\textit{Center for Computational Life Sciences} \\
		\textit{RWTH Aachen University}\\
		Aachen, Germany \\
		patel@netsci.rwth-aachen.de}
		\and
		\IEEEauthorblockN{2\textsuperscript{nd} Michael T. Schaub}
		\IEEEauthorblockA{\textit{Depts of Computer Science and Biology,}\\
		\textit{Center for Computational Life Sciences} \\
		\textit{RWTH Aachen University}\\
		Aachen, Germany \\
		schaub@netsci.rwth-aachen.de}
	}



	\maketitle

	\begin{abstract}
		Bandlimited signals on $k$-simplices can be recovered from samples on appropriately selected subsets of $k$-simplices. However, identifying such sampling sets remains challenging. In this paper, we study random sampling of bandlimited signals defined on simplicial complexes within a probabilistic framework and derive recovery guarantees from independently drawn samples. In particular, we show that a $d$-dimensional bandlimited signal on a simplicial complex can be recovered with high probability from $\oo(d\log d)$ random samples.
		
		Leveraging the Hodge decomposition of simplicial signals, we further study sampling strategies that combine observations across adjacent simplex dimensions. 
		We show that in a probabilistic framework, splitting the signal across gradient, curl, and harmonic components can yield a lower overall sample complexity than single-layer sampling under equal sampling budgets.
		Numerical experiments on a real-world email communication network demonstrate that such ``multi-layer'' i.i.d.\ sampling over different simplex dimensions improves recovery performance compared to a standard approach, where only signals in one dimension are sampled.
	\end{abstract}


	\section{Introduction}
	Signals defined over irregular domains arise in various applications such as sensor networks, biological systems, or social networks \cite{jackson2008social,newman2018networks}. 
	Graph signal processing provides a powerful framework for modeling and analyzing such signals \cite{shuman2013emerging,sandryhaila2014big}. In this setting, where signals are recovered from their subsampled observations on nodes, the sampling theory for bandlimited graph signals is well developed \cite{chen2015discrete,chen2015signal,puy2018random}. 
	However, a number of real-world systems are arguably more naturally represented by models that enable the explicit encoding of higher-order relationships between entities. 
	Simplicial complexes are one framework that incorporates such higher-dimensional structures, and enables the representation of topological relationships beyond pairwise interactions.

	Signals on different simplex dimensions naturally arise in many real-world applications. 
	For example, in communication networks, nodes represent individual users, edges represent pairwise communication links, and triangles represent groups of three users. Accordingly, node-level signals describe user activity, edge-level signals represent communication intensity, and triangle-level signals capture group interactions. 
	Thus, signals on different simplex dimensions provide complementary information about the same underlying system.

	The Hodge decomposition provides a mathematical framework for characterizing the structure of signals on simplicial complexes. 
	In particular, it decomposes a simplicial signal into orthogonal components associated with lower-dimensional simplices, higher-dimensional simplices, and harmonic structures. For example, an edge signal can be decomposed into gradient, curl, and harmonic components, which capture different structural properties of the network. 
	This decomposition highlights how the topology of a simplicial complex influences the structure of signals defined on its different simplex dimensions.

	Building on this topological structure, sampling theory for simplicial signals has recently received increasing attention in the context of so-called topological signal processing~\cite{barbarossa2020topological,schaub2021signal}. 
	For deterministic sampling, it can be shown that a $k$-simplicial bandlimited signal can be recovered from a subset of $k$-simplices \cite{barbarossa2020topological}. 
	These results generalize the sampling theory of graph signals and reveal that recovery of simplicial signals depends not only on the simplex layer of interest but also on the interaction with neighboring simplices. 
	
	Despite these advances, deterministic sampling design is often difficult in practice. Finding a sampling set that guarantees exact recovery may require expensive combinatorial search or prior structural knowledge that is unavailable in many applications. In contrast, random sampling offers a practical and scalable alternative. This motivates the study of sampling theory for simplicial signals in a probabilistic framework. Random sampling theory has been extensively studied for bandlimited graph signals \cite{puy2018random,shen2024random,shen2024reconstruction}; however, corresponding results for simplicial complexes remain relatively underdeveloped, especially in the context of multi-layer sampling across adjacent simplex dimensions.
	
	In this paper, we study random sampling of bandlimited signals on simplicial complexes. The main contributions of this paper are as follows:
	\begin{enumerate}[label=\roman*.]
		\item We first establish a probabilistic recovery framework for single-layer sampling and derive high-probability recovery guarantees for randomly sampled bandlimited signals. Using matrix concentration arguments, we show that a $d$-dimensional bandlimited signal can be recovered with high probability from $\oo(d\log d)$ random samples on $k$-simplices.
		\item We extend this analysis to multi-layer sampling and characterize the advantages of multi-layer observations across adjacent simplex dimensions.
		\item We present numerical experiments on a real-world email communication network that demonstrate the effectiveness of multi-layer sampling, especially when combined with leverage distributions.
	\end{enumerate}

	The paper is organized as follows: Section \ref{sec:preliminaries} recalls preliminaries on simplicial complexes, Hodge Laplacians, Hodge decomposition, and bandlimited simplicial signals, as well as deterministic sampling results. In Section \ref{sec:random_sampling}, we present probabilistic sampling results. Section \ref{sec:experiment} provides numerical experiments on real-world data, and Section \ref{sec:conclusion} concludes the paper and discusses limitations.

	\section{Preliminaries}
	\label{sec:preliminaries}
	In this section, we recall some basics of simplicial complexes, Hodge Laplacian operators, Hodge decomposition, and bandlimited simplicial signals, together with deterministic recovery conditions for such signals.

	A simplicial complex $\kk$ is a collection of simplices satisfying two properties:
	\begin{itemize}
		\item Every face of a simplex in $\kk$ is also contained in $\kk$.
		\item The non-empty intersection of two simplices $\sigma_1, \sigma_2\in \kk$ is a face of both.
	\end{itemize}
	A graph is a special case of a simplicial complex containing only $0$-simplices (nodes) and $1$-simplices (edges); higher-order simplicial complexes additionally include structures such as triangles ($2$-simplices).
	
	Let $N_k$ denote the number of $k$-simplices in a $K$-dimensional simplicial complex $\kk$. The topological structure is encoded by boundary operators $B_k\in \RR^{N_{k-1}\times N_{k}},$ which map each $k$-simplex to its oriented $(k-1)$-faces. The boundary operators satisfy the chain-complex identity $B_{k}B_{k+1}=0$, expressing that the boundary of a boundary is empty.
	
	\paragraph*{Hodge Laplacian and Simplicial Fourier Transform}
	The Hodge Laplacian of order $k$ describes the structure of the $k$-simplices and is defined as
	\begin{align*}
		\ll_0 &= B_1B_1^{\top} \in \RR^{N_0\times N_0},\\
		\ll_k &= B_k^{\top}B_k + B_{k+1}B_{k+1}^{\top} \in \RR^{N_k\times N_k}, \quad 1\leq k\leq K-1,\\
		\ll_K &= B_K^{\top}B_K \in \RR^{N_K\times N_K}.
	\end{align*}
	For $\ll_k$ with $0< k < K$, the first term $B_{k}^{\top}B_{k}$ is the so-called lower Laplacian, which captures interactions induced by $(k-1)$-simplices. The second term $B_{k+1}B_{k+1}^{\top}$ is the upper Laplacian, capturing interactions induced by $(k+1)$-simplices.
	
	As $\ll_k$ is symmetric positive semi-definite, it admits the eigendecomposition:
	\begin{equation*}
		\ll_k=U_k\Delta_k U_k^{\top}, \qquad 0\leq k\leq K
	\end{equation*}
	where $U_k=[u_{k,1},\dots,u_{k,N_{k}}]$ is an orthonormal eigenbasis and $\Delta_k=\text{diag}\big(\lambda_{k,1},\dots,\lambda_{k,N_{k}}\big)$ contains the non-negative eigenvalues. The eigenvectors of $\ll_k$ define the simplicial Fourier basis on $k$-simplices. For a simplicial signal $x_{k}\in \RR^{N_{k}}$, its simplicial Fourier transform is
	\begin{equation}
		\label{eqn:fourier_transform}
		\widehat{x}_k=U_{k}^{\top} x_{k}.
	\end{equation}
	Signals can therefore be analyzed spectrally in terms of Hodge Laplacian eigenmodes.
	
	\paragraph*{Hodge Decomposition}
	Every signal $x_k$ on a simplicial complex can be decomposed into three mutually orthogonal components: gradient, curl, and harmonic \cite{lim2020hodge}. Mathematically, $\RR^{N_k}$ is decomposed as the direct sum:
	\begin{equation*}
		\RR^{N_k} =\underbrace{\textup{im}(B_k^{\top})}_{\text{Gradient}} \oplus \underbrace{\textup{im}(B_{k+1})}_{\text{Curl}} \oplus  \underbrace{\textup{ker}(\ll_k)}_{\text{Harmonic}}.
	\end{equation*}
	Thus, each signal $x_k$ defined over $k$-simplices can be written in terms of induced signals from $(k-1)$-simplices, $(k+1)$-simplices, and a harmonic part on the $k$-simplices. In particular, there exist $x_{k-1}\in \RR^{N_{k-1}}$, $x_{k+1}\in \RR^{N_{k+1}}$, and $x_{k,H}\in \RR^{N_{k}}$ such that
	\begin{equation}
		\label{eqn:sig-k_decompose}
		x_k = B_{k}^{\top}x_{k-1}+B_{k+1}x_{k+1}+x_{k,H}
	\end{equation}
	where $x_{k,H}$ represents the harmonic component of the signal $x_k$, i.e., $\ll_kx_{k,H}=0$. 
	The Hodge decomposition is unique if $x_{k-1}$ and $x_{k+1}$ lie in the span of the eigenvectors associated with non-zero eigenvalues of $B_kB_k^{\top}$ and $B_{k+1}^{\top}B_{k+1}$, respectively, and $x_{k,H}$ lies in the span of the eigenvectors associated with zero eigenvalues of $\ll_k$.

	\paragraph*{Bandlimited Signals}
	Let $\ww_k\subseteq \{1,2,\dots, N_k\}$ be a spectral support set. A signal $x_k$ on $k$-simplices is said to be $\ww_k$-bandlimited if $$\widehat{x}_k(j)=0, \qquad \forall j\notin \ww_k,$$
	where $\widehat{x}_k$ represents the frequency components of $x_k$ defined in \eqref{eqn:fourier_transform}. 
	Equivalently, there exists $\alpha\in \RR^{|\ww_{k}|}$ such that $x_k=U_{k,\ww_{k}}\alpha,$ where $U_{k,\ww_{k}}$ contains eigenvectors of $\ll_k$ indexed by $\ww_{k}$. The associated bandlimited space is
	\begin{equation*}
		V_{\ww_k} := \{x_k\in \RR^{N_k}: x_k= U_{k,\ww_k}\alpha,~ \alpha\in \RR^{|\ww_k|}\}.
	\end{equation*}
	
	Following the Hodge decomposition, $V_{\ww_k}$ can be decomposed into bandlimited subspaces of its neighbors. Let $\ww_{k-1}$, $\ww_{k+1}$, and $\ww_{k,H}$ be the index sets corresponding to the gradient, curl, and harmonic components, respectively. A signal $x_k \in V_{\ww_k}$ has a unique representation as in \eqref{eqn:sig-k_decompose}, where $x_{k-1} \in V_{\ww_{k-1}}$, $x_{k+1} \in V_{\ww_{k+1}}$, and $x_{k,H} \in V_{\ww_{k,H}}$. Consequently, if $d_j$ and $d_{j,H}$ are the dimensions of $V_{\ww_{j}}$ and $V_{\ww_{j,H}}$, respectively, then for each $1\leq k\leq K-1$, we have
	\begin{equation}\label{eqn:bandlimited_dimension-k}
		d_k=d_{k-1}+d_{k+1}+d_{k,H}.
	\end{equation}
	
	\paragraph*{Deterministic Sampling}
	Let $x_k\in \RR^{N_k}$ be a simplicial signal on $k$-simplices and $\ss_k\subset \{1,2,\dots,N_k\}$ be a sampling set of size $S_k$. The sampling matrix $\Phi_{k}\in \{0,1\}^{S_k\times N_k}$ selects entries of $x_k$ indexed by $\ss_k$. Hence the observed samples are $y_k=\Phi_{k}x_k.$
	Barbarossa and Sardellitti \cite{barbarossa2020topological} proposed two deterministic sampling approaches to recover a bandlimited signal $x_k$ on $k$-simplices. The following theorem provides deterministic conditions to recover a bandlimited signal $x_k$ from sample observations $y_k$ as well as adjacent simplicial samples $y_{k-1}$ and $y_{k+1}$.
	\begin{thm}[\!\cite{barbarossa2020topological}]
		\label{thm:sampling_condition}
		Let $x_k$ be in $V_{\ww_k}$.
		\begin{enumerate}
			\item If $\Phi_kU_{k, \ww_k}$ has full column rank, then $x_k\in V_{\ww_k}$ can be recovered from the samples $\Phi_kx_k$.
			\item If $\Phi_{k-1}U_{k-1, \ww_{k-1}}, \Phi_{k+1}U_{k+1, \ww_{k+1}}, \Phi_kU_{k, \ww_{k,H}}$ have full column rank, then $x_k$ can be recovered from multi-layer samples $\Phi_{k-1}x_{k-1}$, $\Phi_{k+1}x_{k+1}$ and $\Phi_kx_k$.
		\end{enumerate}
		Here, $\Phi_j\in \{0,1\}^{S_j\times N_j}$ is the sampling matrix on $j$-simplices.
	\end{thm}
	
	The theorem provides sufficient conditions on the sampling matrix in order to recover all frequency components $\widehat{x}_k$ of $x_k$ (for single-layer sampling) and all frequency components $\widehat{x}_{k-1}$, $\widehat{x}_{k+1}$, and $\widehat{x}_{k,H}$ of the decomposed signal of $x_k$ (for multi-layer sampling).
	
	
	

	\section{Random Sampling}
	\label{sec:random_sampling}
	In this section, we discuss the recovery of bandlimited signals on $k$-simplices in a probabilistic framework. Following the framework of Theorem \ref{thm:sampling_condition}, we study the bandlimited signal recovery on $V_{\ww_k}$ from random sample observations on $k$-simplices and multi-layer simplicial observations.
	
	In order to select a subset of simplices from $j$-simplices, we define a probability distribution $\pp_j$ on $\{1,\dots,N_j\}$. This probability distribution is used as a sampling distribution. We represent it by a vector $\bm{p}_j\in \RR^{N_j}$ with $\bm{p}_j(i)>0$ for each $i=1,\dots, N_j$ and $\sum_{i=1}^{N_j} \bm{p}_j(i)=1$. We associate this distribution with the matrix $P_j:=\text{diag}\,(\bm{p}_j)\in \RR^{N_j\times N_j}.$
	
	A sampling set $\Omega_j:=\{\omega_1,\dots,\omega_{S_j}\}$ is constructed by drawing $S_j$ indices independently with replacement according to $\bm{p}_j$ such that $$\PP(\omega_\ell=i)=\bm{p}_j(i), \quad \forall \ell\in \{1,\dots, S_j\}, \text{ and } \forall i\in \{1,\dots,N_j\}.$$
	For a signal $x\in \RR^{N_j}$, the sampled observations $y\in \RR^{S_j}$ are given by $y_{\ell}:=x_{\omega_\ell},$ where $\ell\in \{1,\dots,S_j\}.$
	
	Our objective is to determine the conditions under which the random sampling operator satisfies the deterministic rank requirements with high probability. By showing that the weighted sampling operator concentrates around its expectation, we derive sufficient conditions on the number of samples $S_k$.
	
	\begin{thm}
		\label{thm:random_sampling_single}
		Let $\Phi_k\in \{0,1\}^{S_k\times N_k}$ be a random subsampling matrix with sampling distribution $\bm{p}_k$ over $k$-simplices. Then each signal $x_k\in V_{\ww_k}$ can be recovered from random sample observations $\Phi_{k}P_{k}^{-\frac{1}{2}}x_k$ with high probability. Moreover, for $\varepsilon,\delta\in (0,1)$, $\sigma_{\min}^2(\Phi_kP_{k}^{-\frac{1}{2}}U_{k, \ww_{k}})>S_k(1-\delta)$ with probability at least $1-\varepsilon$ if $$S_k>\frac{2\big(\big(\nu_{\bm{p}_k}^{\ww_{k}}\big)^2+1\big)(1+\delta/3)}{\delta^{2}}\log\left( \frac{d_k}{\varepsilon} \right),$$ where $\nu_{\bm{p}_k}^{\ww_{k}}:=\max\limits_{1\leq i\leq N_k}\Big\{ \big\|U_{k,\ww_{k}}^{\top}e_i\big\|_2\,\big/ \sqrt{\bm{p}_k(i)} \Big\}$.
	\end{thm}
	
	The proof of Theorem \ref{thm:random_sampling_single} relies on the following concentration inequality.
	
	\begin{thm}[Matrix Bernstein inequality \cite{mackey2014matrix}]
		\label{thm:bernstein_matrix}
		Let $\{Z_i\}_{i=1}^r$ be a sequence of independent random self-adjoint $N\times N$ matrices. Suppose that $\EE(Z_i)=0$, $\|Z_i\|\leq B$ and let $\sigma^2=\Big\|\sum\limits_{i=1}^r \EE(Z_i^2)\Big\|$. Then for all $t>0$,
		\begin{equation}
			\label{eqn:bernstein_matrix}
			\PP\bigg( \lambda_{\max}\Big( \sum_{i=1}^r Z_i \Big)\geq t \bigg)\leq N\exp\bigg( -\frac{t^2/2}{\sigma^2+Bt/3} \bigg)
		\end{equation}
		where $\lambda_{\max}(A)$ is the largest eigenvalue of a matrix $A$.
	\end{thm}
	
	\begin{proof}[Proof of Theorem \ref{thm:random_sampling_single}]
		The idea of the proof is to recover the frequency components $\widehat{x}_k$ of $x_k$ from random samples $\Phi_{k}P_{k}^{-\frac{1}{2}}x_k$. Hence, by Theorem \ref{thm:sampling_condition}, the problem reduces to estimating the probability of $\lambda_{\min}(X)>1-\delta$, where the random matrix $X\in \RR^{d_k\times d_k}$ is defined by $$X:=\frac{1}{S_k}U_{k,\ww_k}^\top P_{k}^{-\frac{1}{2}}\Phi_{k}^{\top}\Phi_{k}P_{k}^{-\frac{1}{2}}U_{k,\ww_{k}}.$$
		Let us define random matrices $$X_i:=\frac{1}{S_k\bm{p}_k(\omega_i)}u_{k,\ww_k}(\omega_i)u_{k,\ww_k}(\omega_i)^{\top},$$ where $u_{k,\ww_k}(\omega_i)=U_{k,\ww_k}^\top e_{\omega_i}$, then $X=\sum_{i=1}^{S_k} X_i$ and the expected value of each $X_i$ is
		\begin{align*}
			\EE(X_i)=\frac{1}{S_k} \bigg(\sum_{j=1}^{N_k} \bm{p}_k(j)\frac{u_{k,\ww_k}(j)u_{k,\ww_k}(j)^{\top}}{\bm{p}_k(j)}\bigg)= \frac{1}{S_k} I_{d_k}
		\end{align*}
		and
		\begin{align*}
			\EE(X_i^2)&=\sum_{j=1}^{N_k}\frac{1}{S_k^2 \bm{p}_k(j)^2} u_{k,\ww_k}(j)u_{k,\ww_k}(j)^{\top}\|u_{k,\ww_k}(j)\|_2^2\bm{p}_k(j)\\
			&\leq \frac{(\nu_{\bm{p}_k}^{\ww_{k}})^2}{S_k^2} U_{k,\ww_k}^{\top} U_{k,\ww_k}= \frac{(\nu_{\bm{p}_k}^{\ww_{k}})^2}{S_k^2} I_{d_k},
		\end{align*}
		where $I_{d_k}\in \RR^{d_k\times d_k}$ is the identity matrix.
		
		Let $Z_i:=X_i-\frac{1}{S_k} I_{d_k}$. Then the matrices $Z_i$ are independent, random, self-adjoint matrices with $\EE(Z_i)=0$ and 
		\begin{align*}
			\|Z_i\|=\Big\|X_i-\frac{1}{S_k} I_{d_k}\Big\|\leq \frac{1}{S_k}\big(\big(\nu_{\bm{p}_k}^{\ww_{k}}\big)^2+1\big)=:B
		\end{align*}
		Moreover,
		{\footnotesize
		\begin{align*}
			\sigma^2:=\Big\|\sum_{i=1}^{S_k} \EE(Z_i^2) \Big\|= \Big\|\sum_{i=1}^{S_k} \EE(X_i^2) -\sum_{i=1}^{S_k} \EE(X_i)^2\Big\|\leq \frac{1}{S_k}\Big(\big(\nu_{\bm{p}_k}^{\ww_{k}}\big)^2+1\Big)
		\end{align*}
		}
		Using the matrix Bernstein inequality (Theorem \ref{thm:bernstein_matrix}), we have
		$$\PP\bigg( \lambda_{\max}\Big( -\sum_{i=1}^{S_k} Z_i \Big)\geq \delta \bigg)\leq d_k\exp\bigg(-\frac{\delta^2/2}{\sigma^2+B\delta/3}\bigg).$$
		Let $Z:=\sum_{i=1}^{S_k} Z_i = X-I_{d_k}$. The eigenvalues of $-Z$ are the negatives of those of $Z$, so $\lambda_{\max}(-Z)=-\lambda_{\min}(Z)$. Subtracting $I_{d_k}$ shifts every eigenvalue by $-1$, so $\lambda_{\min}(Z)=\lambda_{\min}(X)-1$. Hence
		$$\lambda_{\max}(-Z)\geq\delta \iff \lambda_{\min}(X)\leq 1-\delta .$$
		Therefore, $$\PP\big(\lambda_{\min}(X)\leq 1-\delta\big)\leq d_k\exp\bigg( -\frac{\delta^2 S_k}{2\big(\big(\nu_{\bm{p}_k}^{\ww_{k}}\big)^2+1\big)(1+\delta/3)} \bigg)$$ and hence $\lambda_{\min}(X)>1-\delta$ with probability at least $1-\varepsilon$ whenever $S_k$ satisfies the bound in Theorem \ref{thm:random_sampling_single}. This completes the proof.
	\end{proof}
	
	We extend this analysis to a multi-layer framework by leveraging the Hodge decomposition. Since the bandlimited dimension $d_k$ is the sum of gradient, curl, and harmonic components, distributing measurements across adjacent simplicial layers can reduce the total sampling budget compared to sampling only on $k$-simplices. The following theorem characterizes this multi-layer sample complexity.
	\begin{thm}
		\label{thm:random_sampling_multi}
		Let $\Phi_j\in \{0,1\}^{S_j\times N_j}$ be a random subsampling matrix with sampling distribution $\bm{p}_j$ over $j$-simplices. Then each signal $x_k\in V_{\ww_k}$ can be recovered from random sample observations $\Phi_{k-1}P_{k-1}^{-\frac{1}{2}}x_{k-1}$, $\Phi_{k+1}P_{k+1}^{-\frac{1}{2}}x_{k+1}$ and $\Phi_kP_{k}^{-\frac{1}{2}}x_k$ with high probability, provided the total number of samples satisfies
		\begin{multline*}
			m\geq \oo\big(\big(\nu_{\bm{p}_{k-1}}^{\ww_{k-1}}\big)^2\log (d_{k-1})\big)+\oo\big(\big(\nu_{\bm{p}_{k+1}}^{\ww_{k+1}}\big)^2\log (d_{k+1})\big)\\+\oo\big(\big(\nu_{\bm{p}_{k}}^{\ww_{k,H}}\big)^2\log (d_{k,H})\big),
		\end{multline*}
		where $\nu_{\bm{p}_{j}}^{\ww}:=\max\limits_{1\leq i\leq N_{j}}\Big\{ \big\|U_{j,\ww}^{\top}e_i\big\|_2\,\big/ \sqrt{\bm{p}_{j}(i)} \Big\}$.
	\end{thm}
	
	\begin{proof}
		The proof follows from Theorem \ref{thm:random_sampling_single} and Theorem \ref{thm:sampling_condition}. The signal can be recovered from random samples $\Phi_{k-1}P_{k-1}^{-\frac{1}{2}}x_{k-1}$, $\Phi_{k+1}P_{k+1}^{-\frac{1}{2}}x_{k+1}$ and $\Phi_kP_{k}^{-\frac{1}{2}}x_k$ if $\Phi_{k-1}P_{k-1}^{-\frac{1}{2}}U_{k-1,\ww_{k-1}}$, $\Phi_{k+1}P_{k+1}^{-\frac{1}{2}}U_{k+1,\ww_{k+1}}$ and $\Phi_kP_{k}^{-\frac{1}{2}}U_{k,\ww_{k,H}}$ have full rank. In other words, for $\delta\in (0,1)$ the events
		{\small
		\begin{equation}
			\label{eqn:event_random_multilayer}
			\lambda_{\min}(X)>1-\delta, \quad	\lambda_{\min}(Y)>1-\delta, \quad	\lambda_{\min}(Z)>1-\delta,
		\end{equation}
		}
		where the random matrices $X,Y,Z$ are defined by
		{
		\begin{align*}
			X&:=\frac{1}{S_{k-1}}U_{k-1,\ww_{k-1}}^\top P_{k-1}^{-\frac{1}{2}}\Phi_{k-1}^{\top}\Phi_{k-1}P_{k-1}^{-\frac{1}{2}}U_{k-1,\ww_{k-1}},\\
			Y&:=\frac{1}{S_{k+1}}U_{k+1,\ww_{k+1}}^\top P_{k+1}^{-\frac{1}{2}}\Phi_{k+1}^{\top}\Phi_{k+1}P_{k+1}^{-\frac{1}{2}}U_{k+1,\ww_{k+1}},\\
			Z&:=\frac{1}{S_k}U_{k,\ww_{k,H}}^\top P_{k}^{-\frac{1}{2}}\Phi_{k}^{\top}\Phi_{k}P_{k}^{-\frac{1}{2}}U_{k,\ww_{k,H}}.
		\end{align*}
		}
		The events \eqref{eqn:event_random_multilayer} are independent, and their probabilities satisfy
		{\scriptsize
		\begin{align*}
			\PP(\lambda_{\min}(X)>1-\delta)&>1-d_{k-1}\exp\bigg( \frac{-\delta^2S_{k-1}}{2\big(\big(\nu_{\bm{p}_{k-1}}^{\ww_{k-1}}\big)^2+1\big)(1+\delta/3)} \bigg)\\
			&>1-\frac{\varepsilon}{3},\\
			\PP(\lambda_{\min}(Y)>1-\delta)&>1-d_{k+1}\exp\bigg( \frac{-\delta^2S_{k+1}}{2\big(\big(\nu_{\bm{p}_{k+1}}^{\ww_{k+1}}\big)^2+1\big)(1+\delta/3)} \bigg)\\
			&>1-\frac{\varepsilon}{3},\\
			\PP(\lambda_{\min}(Z)>1-\delta)&>1-d_{k,H}\exp\bigg( \frac{-\delta^2S_k}{2\big(\big(\nu_{\bm{p}_{k}}^{\ww_{k,H}}\big)^2+1\big)(1+\delta/3)} \bigg)\\
			&>1-\frac{\varepsilon}{3}
		\end{align*}
		}
		Hence, $\PP\big(\min\{ \lambda_{\min}(X),\lambda_{\min}(Y), \lambda_{\min}(Z) \}>1-\delta\big)>1-\varepsilon$, if the total number of samples $m:=S_{k-1}+S_{k+1}+S_{k}$ is at least
		{\scriptsize
		\begin{multline*}
			m> \frac{2\big(\big(\nu_{\bm{p}_{k-1}}^{\ww_{k-1}}\big)^2+1\big)(1+\delta/3)}{\delta^2}\log\left( \frac{3d_{k-1}}{\varepsilon} \right)\\
			+\frac{2\big(\big(\nu_{\bm{p}_{k+1}}^{\ww_{k+1}}\big)^2+1\big)(1+\delta/3)}{\delta^2}\log\left( \frac{3d_{k+1}}{\varepsilon} \right)\\+\frac{2\big(\big(\nu_{\bm{p}_{k}}^{\ww_{k,H}}\big)^2+1\big)(1+\delta/3)}{\delta^2}\log\left( \frac{3d_{k,H}}{\varepsilon} \right)
		\end{multline*}
		}
		This completes the proof.
	\end{proof}
	
	For a given bandlimited space $V_{\ww_{k}}$, the dimensional constraint \eqref{eqn:bandlimited_dimension-k} implies that the number of samples required to recover a signal from random observations on $k$-simplices is of order $\oo\big(d_k\log (d_k)\big)$, which can be higher than the total number of samples required by multi-layer random observations.

	\section{Experiments}
	\label{sec:experiment}
    In this section, we evaluate the recovery performance of the proposed multi-layer sampling framework compared to single-layer sampling methods on a real-world email communication network.

\begin{figure*}[!t]
		\centering
		\begin{minipage}[b]{0.25\textwidth}
			\centering
			\includegraphics[height=3.6cm]{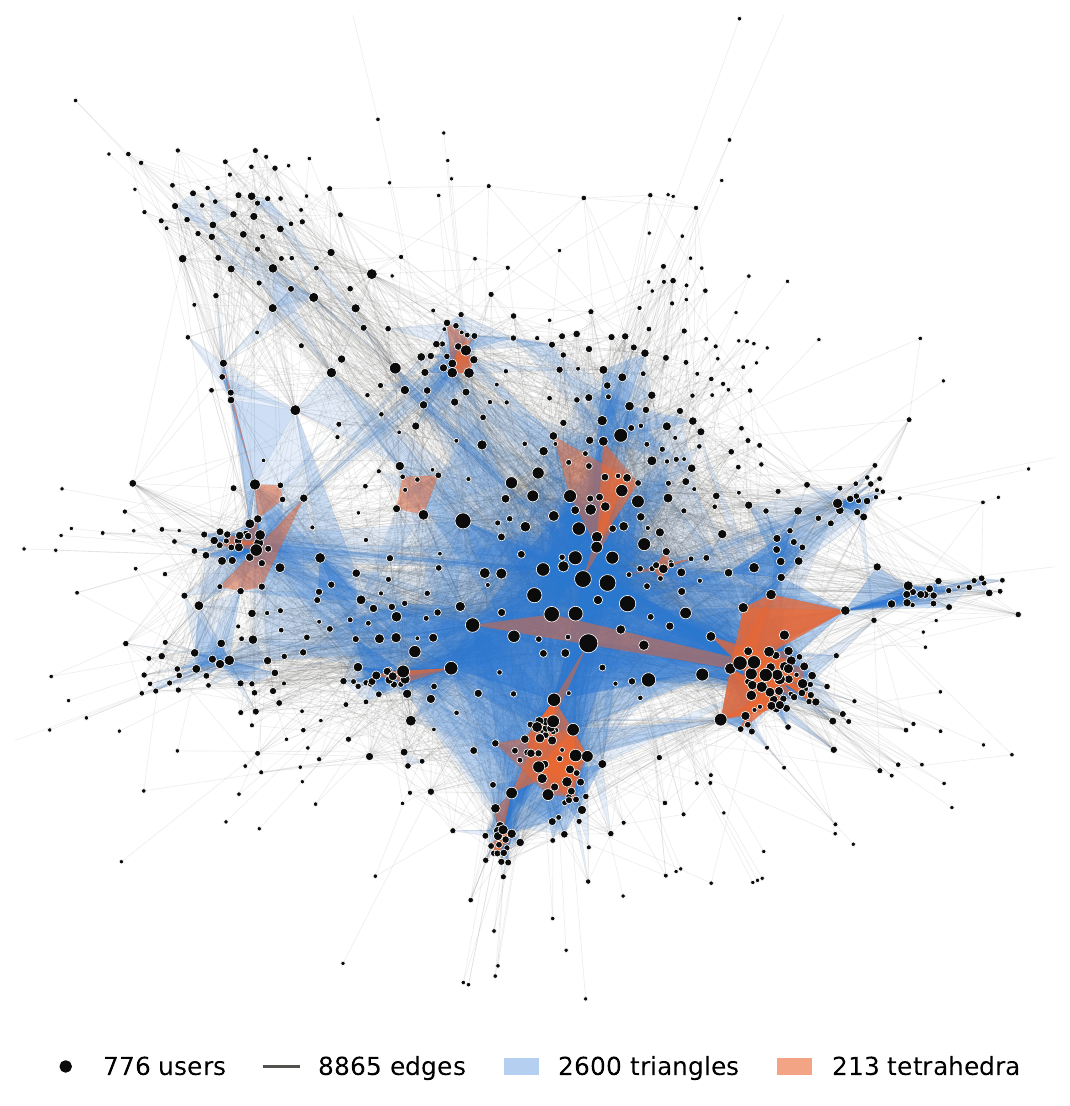}
		\end{minipage}\hfil
		\begin{minipage}[b]{0.32\textwidth}
			\centering
			\includegraphics[height=3.6cm]{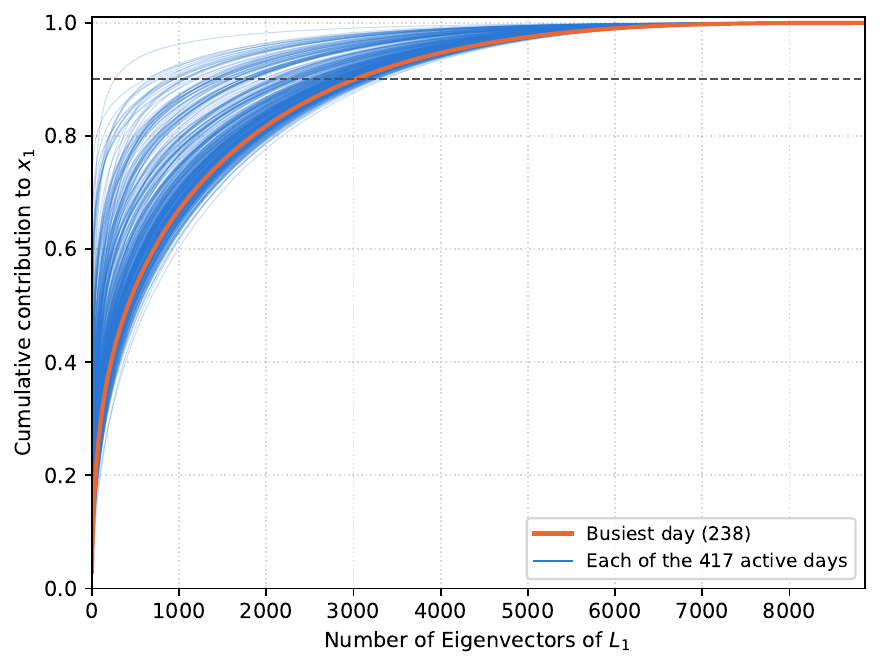}
		\end{minipage}\hfil
		\begin{minipage}[b]{0.40\textwidth}
			\centering
			\includegraphics[height=3.6cm]{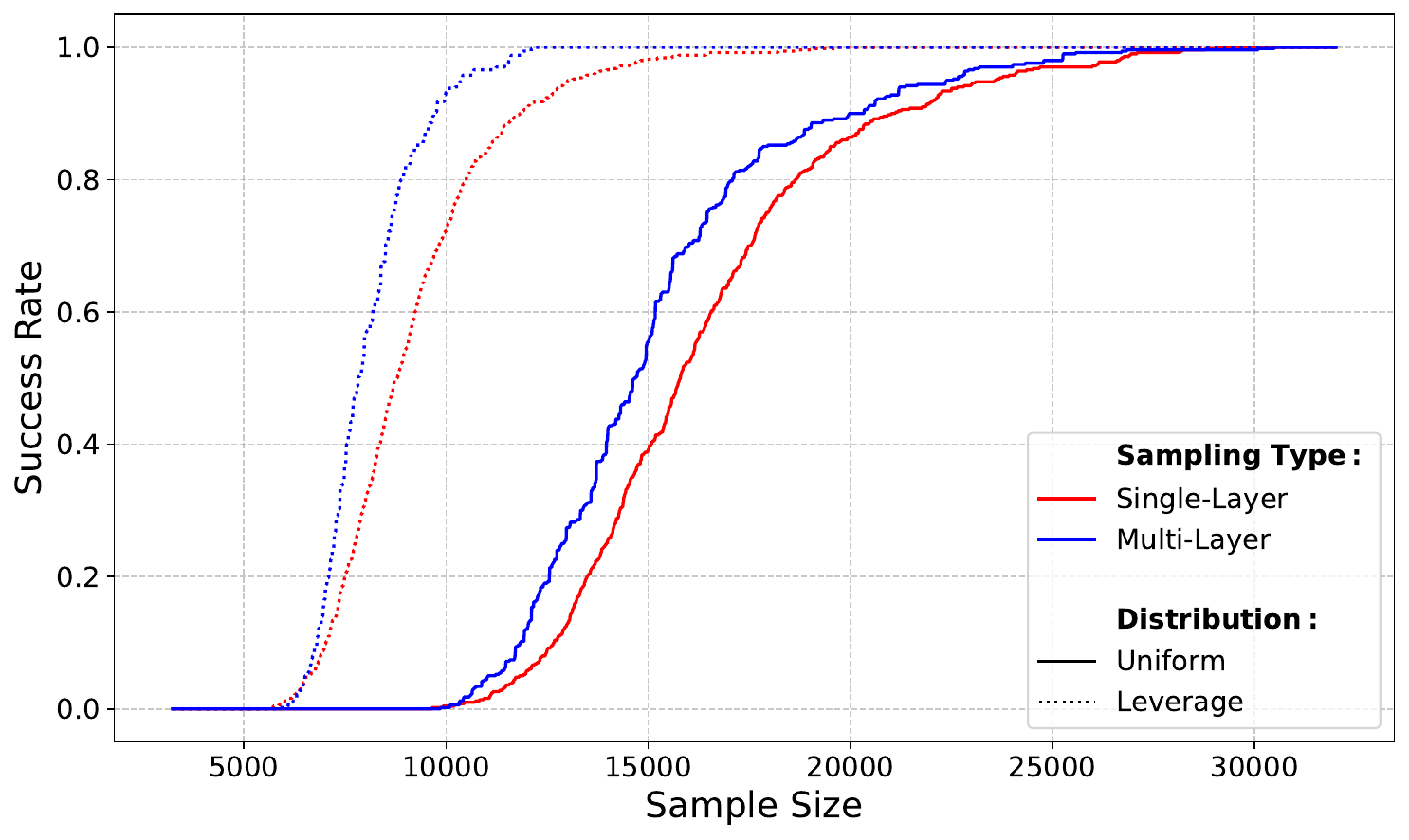}
		\end{minipage}
		\caption{Email communication network. Left: Simplicial complex. Middle: Cumulative energy of the daily edge signals captured by the eigenvectors of $\ll_1$ (dashed: $90\%$). Right: Sampling success on the busiest day.}
		\label{fig:email}
	\end{figure*}

	\paragraph*{Data}
	We use the email network of a European research institution~\cite{paranjape2017motifs}, which records the email exchanges among its members over $803$ days. Nodes are users, and an edge connects two users if they exchanged emails in both directions. Three (four) users form a triangle (tetrahedron) if all pairs among them exchanged emails on the same day, on at least three (four) different days. The resulting simplicial complex (Fig.~\ref{fig:email}, left) consists of $N_0=776$ nodes, $N_1=8865$ edges, $N_2=2600$ triangles, and $N_3=213$ tetrahedra. For each day, we define the edge signal as the net number of emails exchanged between two users $i$ and $j$, $x_1(i\to j)=\#(i\to j)-\#(j\to i),$ where $\#(i\to j)$ is the number of emails from $i$ to $j$ on that day. Each edge is oriented from the user with higher degree to the user with lower degree.

	These edge signals are only approximately bandlimited. On a typical day, $35\%$ of the eigenvectors of $\ll_1$ capture $90\%$ of the signal energy (Fig.~\ref{fig:email}, middle). We use these eigenvectors to define $\ww_1$ and report the results for the busiest day, for which $d_1=3234$ decomposes into $d_0=324$, $d_2=1034$, and $d_{1,H}=1876$.

	\paragraph*{Sampling Distributions}
	We compare single-layer and multi-layer sampling using both uniform and leverage distributions, as summarized in Table~\ref{table:distributions}.

	\begin{table}[h]
		\renewcommand{\arraystretch}{1.35} 
		\caption{Probability distributions for sampling}
		\label{table:distributions}
		\centering
		\footnotesize 
		\begin{tabular}{|l|l|l|}
			\hline
			\textbf{Distribution} & \textbf{Single-layer} & \textbf{Multi-layer} \\
			\hline
			Uniform & $\bm{p}_1=\frac{1}{N_1}\ONE$ &
			\begin{tabular}[c]{@{}l@{}} $\bm{p}_0=\frac{1}{N_0}\ONE$,\\ $\bm{p}_1=\frac{1}{N_1}\ONE$, \\ $\bm{p}_2=\frac{1}{N_2}\ONE$ \end{tabular} \\
			\hline
			Leverage & $\bm{p}_1(i)\propto \|U_{1,\ww_{1}}e_i\|_2^2$ &
			\begin{tabular}[c]{@{}l@{}}
				$\bm{p}_0(i)\propto \|U_{0,\ww_{0}}^\top e_i\|_2^2$, \\
				$\bm{p}_1(i)\propto \|U_{1,\ww_{1, H}}^\top e_i\|_2^2$, \\
				$\bm{p}_2(i)\propto \|U_{2,\ww_{2}}^\top e_i\|_2^2$
			\end{tabular} \\
			\hline
		\end{tabular}
	\end{table}

	\paragraph*{Evaluation}
	The performance is evaluated over $500$ independent trials for each total sampling budget $m$. A trial is considered a successful recovery if $\Phi_{1}U_{1,\ww_{1}}$ has full column rank for single-layer sampling, and if $\Phi_{0}U_{0, \ww_{0}}$, $\Phi_{2}U_{2, \ww_{2}}$, and $\Phi_1U_{1, \ww_{1,H}}$ have full column rank for multi-layer sampling.
	For multi-layer sampling, we start with $(d_0,d_2,d_{1,H})$ samples on the three layers and give each additional sample to the layer with the lowest success rate.

	Figure~\ref{fig:email} (right) shows the empirical recovery probability as a function of the total number of samples $m$. Multi-layer sampling recovers signal with high accuracy with fewer samples than single-layer sampling. This supports the sample-complexity advantage predicted by Theorem \ref{thm:random_sampling_multi}.

	Table~\ref{table:table_thresholds} shows the number of samples required to recover the edge signal with given probabilities. 
	Multi-layer sampling with the leverage distribution achieves the lowest sampling budget at the higher recovery probabilities. 
	Moreover, the leverage probability distribution substantially outperforms the uniform distribution by reducing the coherence of the sampling operator, and distributing samples across layers further reduces the sampling budget, supporting the theoretical advantage of multi-layer sampling.
    \begin{table}[h]
		\renewcommand{\arraystretch}{1.2}
    	\centering
    	\caption{Empirical sampling complexity comparison (\#samples)}
    	\label{table:table_thresholds}
    	\footnotesize 
    	\setlength{\tabcolsep}{4pt} 
    	\begin{tabular}{lcccc}
    		\hline
    		\textbf{Method} & \textbf{$80\%$} & \textbf{$85\%$} & \textbf{$90\%$} & \textbf{$95\%$}\\
    		\hline
    		Uniform single-layer & 18627 & 19495 & 21008 & 23566 \\
    		Uniform multi-layer & 17081 & 17832 & 19963 & 22371 \\
    		\hline
    		Leverage single-layer & 10498 & 11086 & 11817 & 13003 \\
    		Leverage multi-layer & 8879 & 9217 & 9689 & 10380 \\
    		\hline
    	\end{tabular}
    \end{table}

    \section{Conclusion}
    \label{sec:conclusion}
	We studied random sampling of bandlimited signals on simplicial complexes and showed that $\oo(d\log d)$ i.i.d.\ samples suffice for recovery with high probability. 
	Using the Hodge decomposition, we extended this framework to multi-layer sampling.
	Numerical experiments on an email network demonstrate that distributing the sampling budget across Hodge components, particularly through leverage distributions, can substantially improve recovery performance. 
	However, given a fixed total sampling budget, the optimal allocation of samples across layers remains unknown. 
	In our experiments, the allocation is determined empirically based on success rates, which are generally unavailable in practice. 
	Although multi-layer sampling outperforms single-layer sampling on the email network, our experiments on networks with more uniform structures, such as traffic and ocean networks, show that single-layer sampling can perform better. 
	Therefore, characterizing simplicial structures that favor multi-layer sampling remains an important direction for future research.


\bibliographystyle{IEEEtran}
\bibliography{IEEEabrv,reference}

\end{document}